\documentclass[11pt]{article}
\usepackage[margin=1in]{geometry}

\usepackage{iftex}
\ifPDFTeX
  \usepackage[T1]{fontenc}
  \usepackage{lmodern}
  \usepackage[scaled=0.92]{helvet}
\else
  \usepackage{fontspec}
\fi

\usepackage{amsmath,amssymb,graphicx,float,booktabs,tabularx,caption}

\usepackage{listings}
\lstdefinestyle{prompt}{basicstyle=\ttfamily\scriptsize, breaklines=true, breakatwhitespace=true, columns=fullflexible, keepspaces=true, frame=single, framesep=4pt, xleftmargin=4pt, xrightmargin=4pt, aboveskip=6pt, belowskip=8pt}

\usepackage{authblk}
\usepackage[hidelinks]{hyperref}

\title{Characterising localised discreteness of disease progression in multiple sclerosis through guided perturbation}

\author[1,2,*]{Susanne Weber}
\author[1,2,*]{Clemens Schächter}
\author[3]{Sibylle Frase}
\author[3]{Emiel van den Hoven}
\author[1,2]{Martin Wolkewitz}
\author[4]{Dieter A. Häring}
\author[1,2,5]{Harald Binder}
\author[3]{Heinz Wiendl}

\affil[1]{Institute of Medical Biometry and Statistics (IMBI), Faculty of Medicine and Medical Center -- University of Freiburg, Germany}
\affil[2]{Freiburg Center for Data Analysis, Modeling and AI -- University of Freiburg, Germany}
\affil[3]{Department of Neurology and Neuroscience, Medical Center and Faculty of Medicine -- University of Freiburg, Germany}
\affil[4]{Advanced Quantitative Sciences, Development Oncology, Novartis Pharma AG, Basel, Switzerland}
\affil[5]{CIBSS, Centre for Integrative Biological Signalling Studies -- University of Freiburg, Germany}
\affil[*]{First authors, contact: susanne.weber@uniklinik-freiburg.de, clemens.schaechter@uniklinik-freiburg.de}

\date{}

\begin{document}
\maketitle

\section*{Abstract}

Chronic diseases such as multiple sclerosis (MS) unfold over years but are often described as a succession of distinct phases.
State models formalise such descriptions but cannot show which states the data support and which partition a continuum.
To locate discrete structure in disease trajectories, we introduce Discreteness Profiling by Guided Perturbation (dPRO).
dPRO refits a state model to random subsets and guided subsets enriched for state-like trajectories. Discrete states should recur in both, while states cut from a continuum should be easier to recover in the guided ones. Model certainty or a large language model guides selection, and recovery is calibrated against simulated discrete and continuous courses.
In 2,310 patients with MS, the relapse phase, a positive control derived from a binary indicator, behaved most like a discrete state. Other phases lay between the benchmarks, consistent with simulated relapse episodes interrupting continuous progression or with patient heterogeneity.
Thus, dPRO shows where, rather than whether, disease courses support discrete representations.

\section{Introduction}
Chronic disease courses are often described as a succession of distinct phases \cite{lublin_defining_2014}. %, although disease burden may also change gradually \cite{kappos_contribution_2020, lublin_how_2022}.  
Discrete disease states offer a shared language for clinical communication and can inform treatment decisions. Such states can therefore remain useful even when they only approximate the underlying disease dynamics \cite{ganjgahi_ai-driven_2025}.
In multiple sclerosis (MS), for example, clinicians distinguish periods of stability, relapse episodes and phases of progression, each with its own implications for treatment.
However, recent work suggests that these descriptions mark segments of continuous change rather than distinct disease phases \cite{kuhlmann_multiple_2023}. 
This distinction matters for interpretation: treating a transition as a qualitative change in disease requires evidence that the corresponding states are distinct. Therefore, even when discreteness is a deliberate modeling assumption, it still matters to know where the disease itself is discrete and where the model merely draws boundaries through a continuum.
 
The question of which states are discrete has become pressing as data-driven disease models increasingly acquire clinical interpretations \cite{young_uncovering_2018, vogel_four_2021, young_datadriven_2024}.
In MS, such interpretations already inform proposals for trial design: data-driven models have staged grey-matter atrophy \cite{eshaghi_progression_2018}, MRI-derived subtypes differ in disability progression and treatment response and have been proposed for selecting trial participants \cite{eshaghi_identifying_2021}, and subtypes defined jointly from MRI and serum neurofilament predicted treatment effects \cite{willard_combined_2025}. More recently, Ganjgahi et al. described overlapping states along a disease-severity gradient, together with distinct states associated with relapse activity. This representation was used to characterise progression pathways, predict worsening and assess treatment effects \cite{ganjgahi_ai-driven_2025}. These states, however, were described rather than tested for discreteness.
Because such states now shape hypotheses about progression and treatment response, their interpretation needs validation, alongside their predictive performance.

Such validation must distinguish discrete and continuous structure supported by the data from structure imposed by the model.
Statistical models usually build in one of two views. For example, hidden Markov models (HMMs) describe a disease course as transitions between discrete latent states \cite{jackson_multi-state_2011, martino_multivariate_2020, sukkar_disease_2012, kempf_multistate_2025}, while state-space models with a continuous latent state let disease burden change gradually \cite{harvey_forecasting_1990, augermethe_guide_2021, cauchi_individualized_2024}.
Fitting either model alone cannot establish whether a disease course contains discrete phases or where such phases occur, because each model imposes its own structure.
An HMM, for instance, partitions the data into states whether or not the disease process supports them.
Additional states can also improve model fit even when they do not correspond to distinct phases \cite{pohle_selecting_2017, mcclintock_uncovering_2020}.
It therefore remains unclear which fitted states, if any, represent discrete disease phases.%, and hence where a disease course is discrete.

This question relates to the broader problem of distinguishing categorical from continuous latent structure. 
Taxometric methods address this in part by comparing observed with simulated data \cite{meehl_bootstraps_1995, haslam_dimensions_2020}, and other studies compare latent class, factor and mixture models fitted to the same data \cite{lubke_distinguishing_2006}. These approaches assess overall latent structure rather than individual longitudinal states. Yet evidence for discreteness may vary within a single model, as distinct disease phases can coexist with states that merely cut continuous variation. One way to investigate individual states is to ask whether they recur when the model is refitted to perturbed data \cite{yu_veridical_2020}. Repeated subsampling checks whether selected variables or individual clusters reappear \cite{meinshausen_stability_2010, shah_variable_2013, hennig_clusterwise_2007}, and related frameworks test replication on independent data \cite{ullmann_validation_2022}. Reproducibility alone, however, does not establish discreteness: stable partitions can reflect properties of the estimation procedure rather than distinct underlying groups \cite{hennig_clusterwise_2007, ben_david_stability_2006}. To interpret state reproducibility, we therefore need benchmarks that show how the same modelling procedure behaves when the underlying disease course has known discrete or continuous structure.

Discreteness Profiling by Guided Perturbation (dPRO) combines both ideas: dPRO perturbs patient composition to test individual disease states and interprets their recovery against such benchmarks. For this, dPRO refits a state model to different patient subsets and measures how consistently the refitted model recovers the corresponding states. Random patient selection provides a baseline for state recovery. Guided selection deliberately shifts patient composition towards trajectories that can be described more clearly by distinct states. We hypothesise that distinct disease phases remain recoverable across random patient subsets and gain little from guided selection. Conversely, states that partition continuous variation may become easier to recover when trajectories near their boundaries are underrepresented. We compare both baseline recovery and its response to guided selection with simulated discrete and continuous disease courses.

We use two guided selection strategies: model-guided selection favours patients for whom the model identifies a clearly preferred state sequence. LLM-guided selection instead asks a large language model (LLM) which of two patients' trajectories is better described by a few clinically coherent states \cite{zheng_judging_2023}. 
These judgements give a selection criterion outside the HMM and can draw on clinical knowledge encoded in the LLM \cite{singhal_large_2023, singhal_toward_2025}. Gains shared by both strategies therefore reflect trajectory structure that a criterion outside the HMM also recognises.

We apply dPRO to the eight-state HMM that Ganjgahi et al.~\cite{ganjgahi_ai-driven_2025} fitted to MS PATHS. This cohort comprises patients with MS undergoing standardised clinical and MRI assessments during routine care \cite{mowry_harnessing_2020}. We assess recovery using the model’s four clinical meta-states: Early Mild Evolving MS, Asymptomatic Activity, Relapse and Advanced MS.
Evidence for discrete structure was most consistent for the Relapse meta-state: under every selection strategy, its recovery resembled the discrete simulation benchmark. Relapse is derived largely from a binary relapse indicator, and therefore served as a positive control for dPRO. Guided selection improved recovery of the other three meta-states, yet their calibrated indices remained between the discrete and continuous benchmarks. This pattern was qualitatively consistent with simulated courses in which discrete relapse episodes interrupt continuous progression, and with courses that differ between patients. 
These findings show that support for discreteness can differ across clinical meta-states within a single disease model.

\section{Results}

To locate discrete structure in MS, we applied dPRO to 2,310 patients from MS PATHS \cite{mowry_harnessing_2020}. The analysis included 6,891 visits on a six-month grid (median follow-up 24 months; Supplementary Section~S1.2). Seven clinical and MRI measurements (walking speed, manual dexterity, processing speed, relapses, T2 lesion volume, brain parenchymal fraction and new or enlarging T2 lesions) were represented by four published factor scores describing physical disability, brain damage, relapse and subclinical disease activity. These scores were the input to all models.

We used the eight-state Gaussian HMM of Ganjgahi et al.~\cite{ganjgahi_ai-driven_2025} as the reference model. For evaluation, its eight states were grouped into the model's four clinical meta-states: Early Mild Evolving MS, Asymptomatic Activity, Relapse and Advanced MS. Relapse differs from other visits mainly in the relapse factor score (standardised mean difference 2.7, against 0.5 for the other factors), which is derived largely from a binary relapse indicator. Relapse therefore served as a positive control: a meta-state that dPRO should recognise as discrete.

\begin{figure}[H]
\centering
\includegraphics[width=1\linewidth]{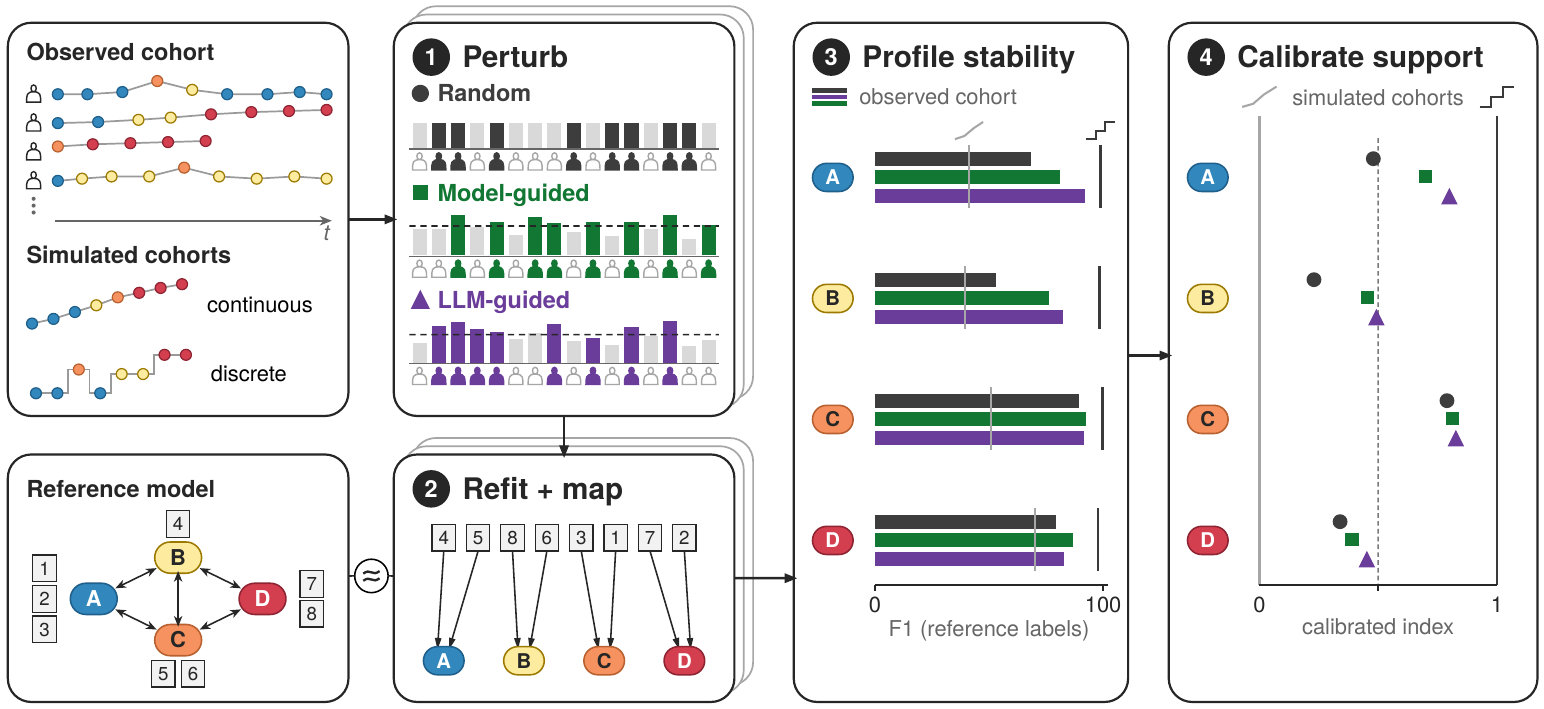}
\caption{Overview of the dPRO framework. Inputs are longitudinal trajectories from the observed cohort, simulated cohorts with discrete and continuous disease courses, together with a reference state model. (1) Perturb: random selection changes patient composition without favouring particular trajectories; model-guided and LLM-guided selection favour state-like trajectories. (2) Refit and map: the state model is refitted to each patient subset, and its fitted states are mapped to the reference meta-states. (3) Profile stability: agreement with the reference visit assignments is measured for each meta-state and selection strategy. (4) Calibrate support: discreteness of states is characterised by calibrating recovery against the simulated discrete and continuous benchmarks.}
\label{dPRO_framework}
\end{figure}

We measured recovery as agreement between the refitted and reference visit assignments at this meta-state level.

 dPRO proceeds in four steps: perturb the patient composition, refit and map the state model, profile stability, and calibrate support against simulated discrete and continuous disease courses (Figure~\ref{dPRO_framework}). Each of three selection strategies (random, model-guided, and LLM-guided using Gemma-4-31B-it) generated 100 subsets containing half the cohort. We refitted an eight-state HMM to each subset, kept the factor definitions fixed, and evaluated recovery on the selected patients' visits. Supplementary Section~S1 details the cohort and model specifications.

\subsection{dPRO step 1: Perturb} 

To infer which states of the reference model reflect discrete disease phases, dPRO refits the model to subsets of its cohort and measures how consistently the state boundaries recur.
Drawing the subsets for refitting from the same cohort changes patient composition while keeping measurements and study setting fixed. A change in recovery therefore arises from patient composition rather than the data source.

We distinguish random and guided selection strategies. Each strategy is applied repeatedly, giving a collection of subsets that each contain half the cohort. 
Random selection gives every patient an equal probability of inclusion and provides the baseline against which guided selection is compared.
Guided selection deliberately shifts the patient mix towards state-like trajectories, away from trajectories with many observations near state boundaries. 

Model-guided selection favours patients whose trajectories support one state sequence more strongly than competing alternatives. We measured this preference by the posterior probability of the most likely sequence. The probabilities are cross-fitted such that patients are evaluated by a fit that has not seen their data. Additionally, drawing new folds introduces variation between repetitions. Each repetition retains the half of patients with the highest posterior probabilities.

The LLM-guided strategy instead selects patients by a criterion outside the model. 
The LLM sees the original values of the same seven measurements for two patients, together with visit timing, and judges which trajectory is better described by a few clinically coherent states with identifiable transitions. Each repetition retains the top half of a ranking sampled from Bradley--Terry preference scores (Methods).

\begin{figure}[H]
\centering
\includegraphics[width=\linewidth]{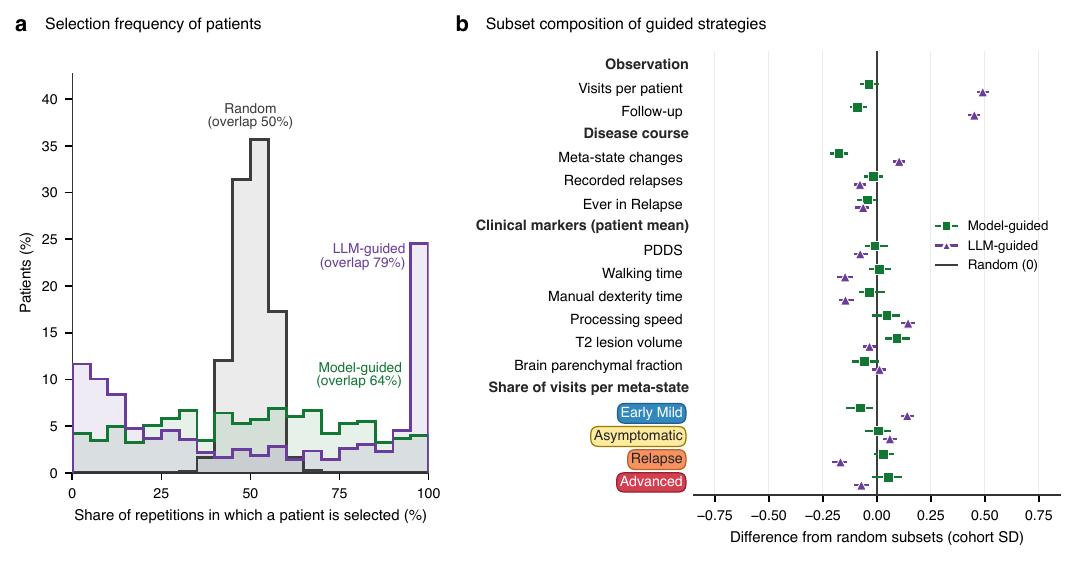}
\caption{Patient selection across repeated perturbations. Each strategy selects 1,155 of the 2,310 patients in 100 repetitions. (a) Distribution of patient-specific selection frequencies, expressed as the percentage of repetitions in which a patient is included. Overlap denotes the percentage of patients in one subset also present in another, averaged over all pairs of repetitions. (b) Composition of model-guided and LLM-guided subsets relative to random subsets. Points show guided-minus-random differences in selected-patient means, averaged across repetitions and divided by the cohort standard deviation. Meta-state changes count changes in reference meta-state between consecutive visits. Clinical markers are patient means over visits, and meta-state shares give the percentage of a patient's visits in each reference meta-state.}
\label{fig:step1}
\end{figure}

The strategies produced different patterns of patient inclusion across repetitions (Figure~\ref{fig:step1}a). LLM-guided selection chose more consistent subsets than model-guided or random selection. On average, two subsets from the same strategy shared 79\% of their patients under LLM-guided, 64\% under model-guided and 50\% under random selection.

LLM-guided selection changed patient composition more than model-guided selection (Figure~\ref{fig:step1}b). Model-guided subsets differed little from random subsets on most measured characteristics. LLM-guided subsets had more visits (3.6 instead of 3.0, $+0.49$ SD), milder disability and a smaller share of Relapse visits ($-0.17$ SD). Clinical markers shifted less than observation density.

\subsection{dPRO step 2: Refit and map}

dPRO then refits the state model to every subset. 
However, the fitted states are numbered arbitrarily \cite{stephens_dealing_2000} and divide the data differently from one refit to the next.
To compare refits, dPRO maps their fitted states to the reference meta-states with a many-to-one mapping.
A mapping criterion scores each such mapping, and the best-scoring one defines the correspondence between fitted states and reference meta-states.

\begin{figure}[H]
\centering
\includegraphics[width=\linewidth]{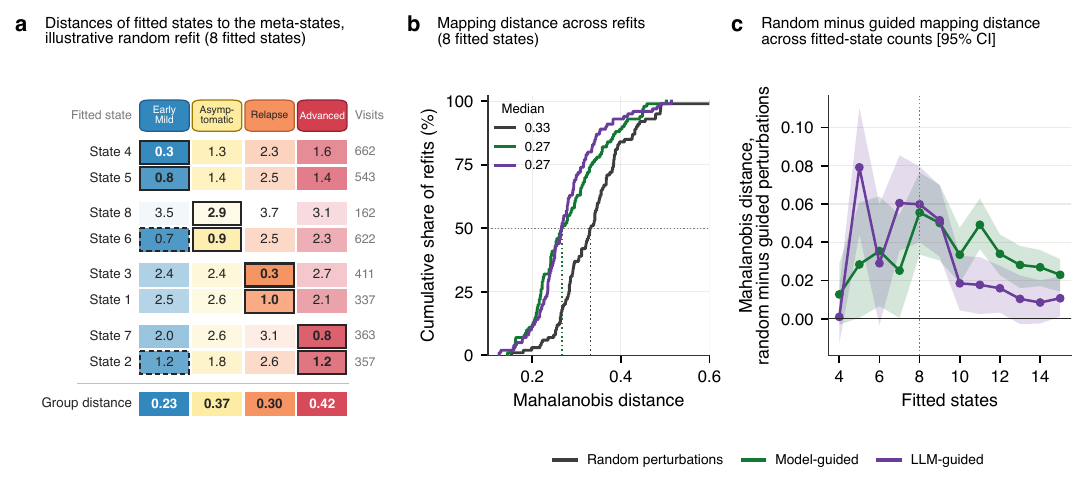}
\caption{
Mapping fitted states to reference meta-states using Mahalanobis distances between mean factor-score profiles. All distances are calculated from the selected patients' visits. (a) Distances between eight fitted states and the four reference meta-states for an illustrative random refit, selected for its proximity to the median mapping distance. Bold cells with solid outlines indicate the chosen assignments; dashed outlines mark the nearest meta-state where it differs from the assigned one. The bottom row shows distances between the mapped groups and their reference counterparts. (b) Cumulative distributions of the average mapping distance per meta-state across 100 refits per strategy. (c) Differences between random and guided perturbations across 4--15 fitted states. Positive values indicate smaller distances under guided selection.}
\label{fig:step2}
\end{figure}

In MS PATHS, where the criterion was the Mahalanobis distance between mean factor-score profiles, correspondence between fitted states and reference meta-states varied markedly (Figure~\ref{fig:step2}a). In an illustrative random refit, states mapped to Relapse closely matched the reference profile, whereas those mapped to Asymptomatic Activity showed weaker correspondence. Across random perturbations, 56\% of fitted states assigned to Asymptomatic Activity were individually closer to another reference meta-state, most often Early Mild.  Such assignments occur because the mapping optimises grouped profiles jointly and must represent every reference meta-state.

Guided selection reduced the mapping distance (Figure~\ref{fig:step2}b). The median distance, where smaller values mean closer correspondence, fell from 0.33 under random selection to 0.27 under both guided strategies. To examine whether this comparison depended on the number of fitted states, we repeated the analysis with 4--15 states. The advantage of model-guided selection persisted from 5 to 15 states; that of LLM-guided selection was largest between 5 and 9 states and small at higher state counts (Figure~\ref{fig:step2}c). Guided subsets therefore yield refits whose mean profiles resemble the reference more closely.

\subsection{dPRO step 3: Profile stability}

Close mapping does not guarantee that individual visits keep their meta-state. We therefore assessed whether the mapped states recovered the reference visit assignments. Recovery was measured by F1, which combines precision and recall on a 0--100 scale. For each meta-state, the stability profile combined F1 under random selection with the gain in F1 under each guided strategy. Scores were evaluated on the selected patients' visits.

\begin{figure}[H]
\centering
\includegraphics[width=\linewidth]{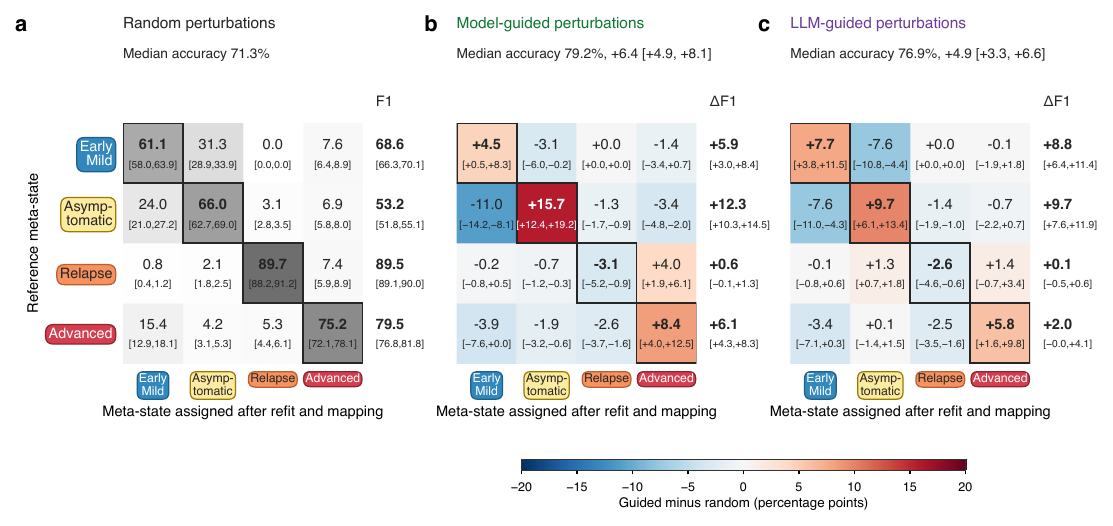}
\caption{Recovery of reference visit assignments under random and guided patient selection. Rows indicate reference labels and columns indicate assignments after refitting and mapping. (a) Random perturbations: cells show the mean percentage of each reference meta-state’s visits assigned to each meta-state across refits. Outlined diagonal cells give recall; the adjacent column reports median F1. (b) model-guided and (c) LLM-guided perturbations: cells show changes in these percentages relative to random perturbations. Red indicates an increase and blue a decrease in the share assigned to the corresponding column. The $\Delta$F1 columns report guided gains (Hodges--Lehmann shifts) relative to random perturbations. Bracketed values are bootstrap 95\% CIs.}
\label{fig:step3}
\end{figure}

Under random selection, refits recovered Relapse better than the other meta-states. Early Mild and Asymptomatic Activity, by contrast, were frequently assigned to one another (Figure~\ref{fig:step3}a). F1 was highest for Relapse (89.5) and lowest for Asymptomatic Activity (53.2); Advanced MS (79.5) and Early Mild (68.6) lay between them.

Guided selection reduced confusion between Early Mild and Asymptomatic Activity (Figure~\ref{fig:step3}b,c). The largest F1 gains occurred for Asymptomatic Activity: 12.3 points under model-guided and 9.7 under LLM-guided selection. Early Mild and Advanced MS gained less, and Relapse gained almost nothing (0.6 points under model-guided and 0.1 under LLM-guided selection), although at an F1 of 89.5 it had little room to improve. Thus, the reassignment patterns and F1 summaries both showed improvement for Asymptomatic Activity, while Relapse combined high baseline recovery with little additional gain.

\subsection{dPRO step 4: Calibrate support}

As recovery depends on observation design as well as on disease structure, we compared the observed profiles with those obtained from simulated cohorts with known generating processes. These cohorts kept the number of patients and each patient’s visit schedule. The discrete benchmark generated observations from the reference HMM, while the continuous benchmark used a state-space model with continuously evolving latent disease burden.

Each simulated cohort was labelled by the fixed reference model and analysed using the same refitting, mapping and recovery procedures. For each meta-state and selection strategy, we calculated a calibrated discreteness index that places observed median F1 on a scale from 0 (continuous benchmark) to 1 (discrete benchmark).

\begin{figure}[H]
\centering
\includegraphics[width=\linewidth]{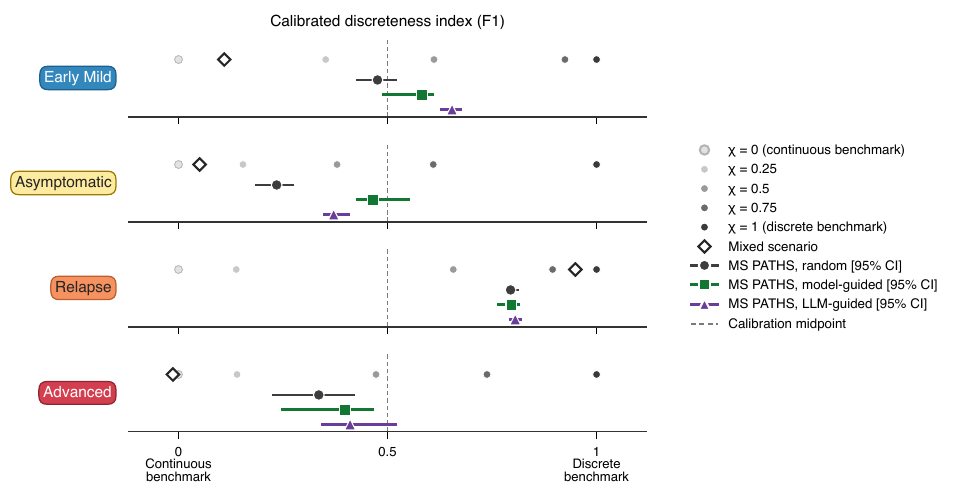}
\caption{Calibrated recovery of the four reference meta-states and simulated disease courses. Rows show the four reference meta-states. The calibrated index places median F1 relative to the continuous benchmark, anchored at 0, and the discrete benchmark, anchored at 1. Grey circles represent scenarios with discrete-process probability $\chi=0$ (continuous benchmark), 0.25, 0.5, 0.75 (heterogeneous scenarios) and 1 (discrete benchmark); open diamonds represent the mixed scenario, where discrete relapse episodes interrupt continuous progression. These simulated results summarise cohorts analysed under random perturbations. Black circles, green squares and purple triangles show MS PATHS under random, model-guided and LLM-guided perturbations, respectively, with bootstrap 95\% CIs.}
\label{fig:step4}
\end{figure}

Relapse showed the strongest and most consistent calibrated support for discrete structure (Figure~\ref{fig:step4}). Its index was 0.79 under random selection (95\% confidence interval [CI] 0.78--0.81) and remained close to the discrete benchmark under both guided strategies (0.80 and 0.81).
The other meta-states lay between the benchmarks under every strategy. Early Mild lay near or above the midpoint (0.48 under random, 0.58 under model-guided and 0.65 under LLM-guided selection). Asymptomatic Activity stayed closer to the continuous benchmark (0.23, 0.46 and 0.37), and Advanced MS lay between the benchmarks (0.34, 0.40 and 0.41).

To explore how discrete and continuous dynamics might combine to produce the contrast between Relapse and the other meta-states, we also examined mixed and heterogeneous scenarios. In the mixed scenario, discrete relapse episodes interrupted continuous progression within patients. In the heterogeneous scenarios, different proportions of patients followed either the discrete or the continuous generating process; their indices spread across the whole scale. Under random selection, the mixed scenario reproduced the qualitative contrast observed in MS PATHS, high recovery of Relapse alongside lower recovery of the non-Relapse meta-states, although the non-Relapse meta-states lay above their mixed-scenario values. The heterogeneous scenario with $\chi=0.5$ placed all four meta-states within 0.15 of their observed values but did not separate Relapse as clearly.

Within the reference model and generating processes examined here, Relapse behaved most consistently as a discrete state, in line with its derivation from a binary indicator, whereas support for the other meta-states was intermediate and depended on patient composition.

\section{Discussion}
Applying dPRO to MS PATHS, we found that support for discrete structure differed between clinical meta-states. Relapse was recovered well under random selection, and its calibrated index stayed closest to the discrete benchmark. Because Relapse is derived largely from a binary relapse indicator, this confirms that dPRO recognises a discrete state built into the data. The other meta-states lay between the benchmarks, and their recovery depended on which patients were included. The observed profile was qualitatively consistent both with the mixed scenario, which builds in discrete relapse episodes, and with a heterogeneous scenario, in which patients differ in their course. A single model can thus contain states that differ in how strongly they represent distinct disease phases. Taxometric tests judge a latent structure as a whole, and cluster-wise stability shows whether a state recurs; dPRO adds a calibration that asks whether a state recurs as well as a discrete one would.

This pattern is compatible with accounts of MS as a continuum involving overlapping pathological processes \cite{kuhlmann_multiple_2023} and with evidence that disability can accumulate independently of relapses \cite{kappos_contribution_2020, lublin_how_2022}. A continuum view need not exclude discrete episodes within a broader course of gradual change. The original HMM study itself supported a continuum view and identified distinct states only for relapses and for periods of high asymptomatic radiological activity \cite{ganjgahi_ai-driven_2025}. Our results agree with that study on relapses. In MS PATHS, where subclinical activity is captured by new or enlarging T2 lesions accumulated between visits rather than by gadolinium enhancement, Asymptomatic Activity behaved more like a section of a continuum: its calibrated index remained closer to the continuous than to the discrete benchmark, and more than half of the fitted states mapped to it lay closer to another meta-state, most often Early Mild. Because this measurement integrates activity over 6--12-month intervals and state 4 also includes relapse visits, this result does not test the gadolinium-defined state of the original study.

Several limitations qualify these findings. First, recovery in dPRO is evaluated against a fixed grouping of the reference model's states, and although the number of states in the refitted models can vary, every solution is mapped to the same grouping by mean factor-score profiles. If that grouping is not optimal, recovery and calibrated support may change. A mapping that also uses the transition matrix, grouping states between which patients move, could change the results for states with overlapping profiles such as Asymptomatic Activity. Applied to several candidate reference solutions, such as different state numbers or groupings, dPRO could also show which of them best reflects distinct disease phases.

Second, the data limit what can be identified. With a median of three visits over 24 months, transitions are rarely observed, so the analysis largely tests the stability of individual visit assignments. MS PATHS records no gadolinium-enhancing lesions, new or enlarging T2 lesions accumulate between visits, and visit frequency depends partly on the occurrence of relapses. Heterogeneous and changing disease-modifying treatments affect relapses and subclinical activity in particular.

Third, guided selection changes patient composition. The strategies can favour patients who differ in disease severity, observation density, follow-up duration and trajectory structure. In our application, LLM-guided selection included patients with longer and more densely observed trajectories and milder disability, so its gains may partly reflect differences in the information available to the model and apply to these patients. The LLM's judgement changed in 19.3\% of pairs when the presentation order was reversed \cite{hager_evaluation_2024}, and LLM-guided calibration retained the selected patients and their visit schedules, so its indices are conditional on these groups. Multiple guided strategies can nevertheless provide complementary evidence. In our example, model-guided subsets differed little from random subsets in visit counts and follow-up, yet improved recovery of Asymptomatic Activity even more than LLM-guided subsets did (12.3 against 9.7 points), and both left Relapse almost unchanged. Combining strategies that shift composition in different ways can therefore help separate the effect of available information from that of trajectory structure.

For applied disease modelling, our findings suggest asking two separate questions of each state: does it represent a distinct phase, and is it useful in practice? For clinical use, a relapse state defined directly by the relapse indicator may be preferable, because visits without a recorded relapse can otherwise be assigned to Relapse through their scores on the other variables. A state may help summarise disease severity or predict outcomes even when support for a distinct phase is limited. Conversely, reproducible separation alone does not establish clinical usefulness. Further work should assess dPRO across alternative reference-state resolutions and independent cohorts, including trial data with gadolinium-enhancing lesions, and examine recovery beyond the selected patient groups. Subsets matched or stratified by observation density and follow-up would show how much of the guided gain remains once the available information is equal.

Within the MS PATHS reference model and simulation benchmarks examined here, Relapse behaved most consistently as a discrete state, in line with its derivation from a binary indicator, while support for the other meta-states was intermediate and shaped by patient composition and measurement. dPRO assesses this support state by state, without discarding states that are useful but not discrete.

\bibliography{HMM_state_space_paper}
\bibliographystyle{vancouver}

\section{Methods}

\subsection{Data and reference model}
\label{sec:data-reference}

Consider a longitudinal dataset consisting of $N$ individuals, with individual $i$ observed at $J_i$ time points. Each observation $x_{ij}\in\mathbb{R}^p$ contains $p$ measurements recorded for individual $i$ at time $t_{ij}$. We denote the observed trajectory by $X_i=(x_{i1},\dots,x_{iJ_i})$ and the dataset by $\mathcal{D}=\{X_i\}_{i=1}^{N}$.

Let $\mathcal{M}_K(\vartheta)$ denote a state model with $K$ states and parameters $\vartheta$. A reference model $\mathcal{M}_0=\mathcal{M}_{K_0}(\vartheta_0)$ assigns a state label $z^0_{ij}\in\{1,\dots,K_0\}\subset\mathbb{N}$ to each observation $x_{ij}$, yielding a sequence of state labels $Z^0_i=(z^0_{i1},\dots,z^0_{iJ_i})$ for each trajectory $X_i$.

Models refitted to subsets of $\mathcal{D}$ (Section~\ref{sec:perturbations}) are compared through reference labels $m_{ij}\in\{1,\dots,M\}$, where $M\leq K_0$ is the number of reference categories to be recovered. 
They are obtained as $m_{ij}=g(z^0_{ij})$ with a surjective grouping map $g:\{1,\ldots,K_0\}\to\{1,\ldots,M\}$ ($g$ is the identity if $M=K_0$).
The reference model and reference labels remain fixed throughout the analysis.

We focus on hidden Markov models (HMMs). An HMM $\mathcal{H}_K(\vartheta)$ with parameters $\vartheta=(\pi,P,b_1,\dots,b_K)$ links observations to hidden states $z_{ij}\in\{1,\dots,K\}$. Here, $\pi_k$ is the initial probability of state $k$, $P_{\ell k}(\Delta t)$ is the probability of moving from state $\ell$ to state $k$ over an interval of length $\Delta t$, and $b_k$ is the observation density or probability mass function in state $k$. Writing $\Delta t_{ij}=t_{ij}-t_{i,j-1}$, the model is defined, conditional on observation times, by
\[
\begin{aligned}
\Pr_{\vartheta}(z_{i1}=k)&=\pi_k,\\
\Pr_{\vartheta}(z_{ij}=k\mid z_{i1},\dots,z_{i,j-1})&=P_{z_{i,j-1},k}(\Delta t_{ij}),\qquad j\geq2,\\
p_{\vartheta}(x_{ij}\mid Z_i)&=b_{z_{ij}}(x_{ij}),
\end{aligned}
\]
with observations conditionally independent given $Z_i$. Rabiner~\cite{rabiner_tutorial_1989} provides a detailed introduction.

Viterbi decoding~\cite{viterbi_error_1967} gives the model-assigned sequence $Z_i(\vartheta)=\arg\max_{Z\in\{1,\dots,K\}^{J_i}}p_{\vartheta}(X_i,Z)$, where $Z$ ranges over candidate state sequences and $p_{\vartheta}(X_i,Z)$ is the joint likelihood of the trajectory and its state sequence. 

\subsection{Latent discreteness and hypothesis}
\label{sec:latent-discreteness}

For a fixed reference model $\mathcal{M}_0$ and reference labels $m_{ij}$, we call reference category $m\in\{1,\dots,M\}$  latently discrete if (i) its observations arise from a distinct regime of the generating process and (ii) that regime's observation distribution is separated from those of neighbouring regimes.
In contrast, a reference category may partition a region of a continuously varying latent process without a distinct regime at its boundaries. Here, boundaries refer to the partition of observations induced by the fixed reference labels. 

The guiding hypothesis is that these structures respond differently to changes in the composition of individuals. Well-separated discrete states should remain reproducible after refitting to random subsets, with little additional improvement when selection favours state-like trajectories. Boundaries drawn through a continuum may depend more strongly on which trajectories enter the fit. Therefore, when guided selection reduces observations near the state boundaries, the resulting assignments become more reproducible. 

\subsection{Perturbation strategies}
\label{sec:perturbations}

To examine these responses within the same study setting, dPRO varies the composition of individuals by selecting complete trajectories from $\mathcal{D}$. Each strategy $\omega\in\{\mathrm{rand},\mathrm{model},\mathrm{LLM}\}$ generates $R$ subsets,
\[
\mathcal{S}_r^\omega\subseteq\mathcal{D},\qquad
|\mathcal{S}_r^\omega|=N_f=\lfloor fN\rfloor,\qquad
r=1,\dots,R,\quad 0<f<1.
\]
All observations of each selected individual are retained, and all strategies use the same subset size. Random selection provides the baseline against which changes under the two guided strategies are assessed.

\paragraph{Random selection ($\omega=\mathrm{rand}$).} Each repetition samples $N_f$ individuals uniformly without replacement from $\mathcal{D}$. Repetitions are drawn independently, giving reference categories a baseline level of recovery under changes in the composition of individuals.

\paragraph{Model-guided selection ($\omega=\mathrm{model}$).} This strategy favours trajectories for which the state model supports an unambiguous assignment. Individuals are ranked by a certainty score appropriate to the model's assignment rule. Scores are obtained by cross-fitting: $\mathcal{D}$ is divided into $V$ folds, a model fitted to the other folds scores each held-out fold, and the resulting scores are combined across individuals. Preprocessing parameters are estimated within the training folds, and new fold assignments are drawn in each repetition.

For an HMM, certainty is the posterior probability of the most likely state sequence. An individual in held-out fold $v$ is scored by $\mathcal{H}_{K_0}(\hat\vartheta^{(-v)})$, which has the reference model's state count but is fitted without fold $v$. With $\hat Z_i=Z_i(\hat\vartheta^{(-v)})$ denoting the Viterbi sequence, the certainty score is
\[
c_i=p_{\hat\vartheta^{(-v)}}(\hat Z_i\mid X_i)=\frac{p_{\hat\vartheta^{(-v)}}(X_i,\hat Z_i)}{\sum_{Z}p_{\hat\vartheta^{(-v)}}(X_i,Z)}.
\]
The numerator is the joint likelihood of the trajectory and its Viterbi sequence; the denominator is the marginal likelihood of the trajectory, computed with the forward algorithm~\cite{rabiner_tutorial_1989}. The score approaches one when a single state sequence accounts for almost all of the trajectory's likelihood, and decreases as competing sequences gain support. Each repetition retains the $N_f$ individuals with the highest certainty scores $c_i$, and includes their complete trajectories in $\mathcal{S}_r^{\mathrm{model}}$.

\paragraph{LLM-guided selection ($\omega=\mathrm{LLM}$).} The second guided strategy uses a criterion external to the state model to select for state-like trajectories. Here, an LLM judges which of two trajectories can be more clearly represented by a small number of coherent states separated by identifiable transitions. Pairwise judgements suit LLMs, which rank items effectively in this format \cite{qin_large_2024}. It receives the measurements of trajectories $X_a$ and $X_b$ ($a\ne b$) together with their observation times, while the reference-model state sequences $Z_a^0$ and $Z_b^0$ are withheld. The LLM returns a judgement $a\succ b$ or $b\succ a$, where $a\succ b$ denotes that $X_a$ is considered more state-like than $X_b$. Because LLM judges \cite{zheng_judging_2023, wang_large_2024} and LLMs in clinical tasks \cite{hager_evaluation_2024} are prone to presentation-order bias, each pair is presented in both orders, which also shows whether judgements are consistent under order reversal.

A penalised Bradley--Terry model~\cite{bradley_rank_1952}, as used to rank language models from pairwise preferences \cite{chiang_chatbot_2024}, combines these judgements into preference scores $\psi_i$. Regularisation stabilises score estimation; the penalty and score centring are specified in Supplementary Section~S2. The scores define the preference probability
\[
\Pr(a\succ b)=\frac{1}{1+\exp[-(\psi_a-\psi_b)]}.
\]
Consistent judgements under order reversal contribute one comparison; inconsistent judgements contribute opposing comparisons with weight one-half each. 

Each repetition samples a Plackett--Luce ranking~\cite{luce_individual_1959, plackett_analysis_1975} with weights $\exp(\psi_i/\tau)$, where $\tau$ is the ranking temperature, and retains its first $N_f$ individuals as $\mathcal{S}_r^{\mathrm{LLM}}$. Rankings are sampled using the Gumbel-top-$k$ trick \cite{kool_stochastic_2019}. For $\tau=1$, $a$ precedes $b$ in these rankings with the preference probability given above. Thus, higher-scoring trajectories are preferentially retained while memberships vary between repetitions. Further details of the application-specific comparison protocol are given in Supplementary Section~S2.

\subsection{Refitting, mapping and stability profiles}
\label{sec:refit-mapping}

Each selected subset $\mathcal{S}_r^\omega$ is used to refit the state model, giving $\hat{\mathcal{M}}_r^\omega$ and assignments $\hat z_{ij}^{(\omega,r)}$ for its observations. All strategies use the same model specification, fitting procedure and preprocessing rules, with fitted quantities estimated from the selected subset only. Refits have $K\geq M$ states. To compare their assignments with the fixed reference labels $m_{ij}$, the fitted states must first be aligned with the reference categories.

For a given refit, let $\Phi$ contain all permissible many-to-one mappings $\varphi:\{1,\dots,K\}\to\{1,\dots,M\}$ from its $K$ fitted states to the $M$ reference categories defined in Section~\ref{sec:data-reference}. Every fitted state is assigned to one reference category, and every reference category must receive at least one fitted state. Each candidate mapping gives labels $\varphi(\hat z_{ij}^{(\omega,r)})$ for the selected observations. Afterwards, a criterion $s$ scores the resulting solution, with smaller values indicating closer correspondence between mapped states and reference categories. The criterion may compare measurement profiles or label agreement. The retained mapping and final labels are
\[
\varphi^*=\arg\min_{\varphi\in\Phi}s(\varphi),\qquad
\hat m_{ij}^{(\omega,r)}=\varphi^*(\hat z_{ij}^{(\omega,r)}).
\]

We instantiate $s$ using the Mahalanobis distance between group means~\cite{de_maesschalck_mahalanobis_2000}. For reference category $m$, let $A_{rm}^{0,\omega}$ contain the selected observations with reference label $m_{ij}=m$, and $A_{rm}^\omega(\varphi)$ those assigned to $m$ after applying the candidate mapping. With $\bar x_A$ denoting the mean measurement vector in group $A$,
\[
\begin{aligned}
d(A,B;\hat\Sigma_r^\omega)&=\sqrt{(\bar x_A-\bar x_B)^{\top}(\hat\Sigma_r^\omega)^{-1}(\bar x_A-\bar x_B)},\\
s(\varphi)&=\frac{1}{M}\sum_{m=1}^{M}d\{A_{rm}^{0,\omega},A_{rm}^\omega(\varphi);\hat\Sigma_r^\omega\},
\end{aligned}
\]
where $\hat\Sigma_r^\omega$ is the empirical covariance matrix of all observations in $\mathcal{S}_r^\omega$. The minimum $s(\varphi^*)$ is the refit's mapping distance. 

After establishing correspondence, state recovery is measured by agreement between the mapped and reference labels on the observations in $\mathcal{S}_r^\omega$. Overall agreement is summarised by accuracy and category-specific agreement by F1. For reference category $m$,
\[
\mathrm{F1}_{rm}^{\omega}=100\,\frac{2\,\mathrm{TP}_{rm}^{\omega}}{2\,\mathrm{TP}_{rm}^{\omega}+\mathrm{FP}_{rm}^{\omega}+\mathrm{FN}_{rm}^{\omega}},
\]
where TP counts observations assigned to $m$ by both models, FP those assigned to $m$ only by the refit, and FN those assigned to $m$ only by the reference. 

Across repetitions, each reference category's stability profile combines its F1 distribution under random selection, summarised by its median and spread, with the gain under each guided strategy. The guided gain $\Delta_m^\omega$ (shown as $\Delta$F1 in the figures) is the median of all $R^2$ differences between guided and random F1 scores, the two-sample Hodges--Lehmann shift~\cite{hodges_estimates_1963}. Repetitions are compared without pairing, and positive gains indicate higher recovery under guided selection. The mathematical definition and bootstrap CI calculation are given in Supplementary Section~S1.3.

\subsection{Calibration against simulation benchmarks}
\label{sec:calibration}

The resulting stability profiles describe how well the reference labels are recovered, but their interpretation depends on the information available. A continuous process can yield a reproducible partition, while sparse or noisy observations can make a discrete state difficult to recover. Moreover, guided subsets may differ systematically in their numbers of observations and follow-up durations. dPRO therefore runs the same perturbation, refitting, mapping and evaluation procedure on data simulated under specified discrete and continuous generating processes with the observation design of $\mathcal{D}$ \cite{morris_using_2019}.

The simulated cohorts keep the individuals of $\mathcal{D}$ with their observation counts and times. Starting conditions can be informed by the observed trajectories to preserve baseline heterogeneity. Generating models are specified separately from the state model being assessed: an HMM can provide a discrete benchmark through state transitions and state-conditional observations, while a state-space model can provide a benchmark with continuously valued latent variables. Mixed and heterogeneous scenarios examine structures between these alternatives (Table~\ref{tab:simulation-worlds}).

\begin{table}[H]
\centering
\caption{Generating processes used to interpret state-specific stability. Their numerical specifications depend on the application.}
\label{tab:simulation-worlds}
\small
\begin{tabularx}{\linewidth}{lX}
\toprule
Scenario & Generating process \\
\midrule
Discrete & Observations arise from a finite set of latent states with specified observation distributions and dynamics. \\
Continuous & Observations arise from continuously evolving latent variables, with an observation model accounting for measurement variability. \\
Mixed & Discrete episodes or phases coexist with continuous dynamics within an individual's trajectory. \\
Heterogeneous & Different individuals follow different processes; for example, each follows the discrete process with probability $\chi$ and the continuous process otherwise. \\
\bottomrule
\end{tabularx}
\end{table}

For multivariate numerical measurements, one example of a continuous generator is a local linear trend state-space model~\cite{harvey_forecasting_1990}. Its $q$-dimensional latent levels $\nu_{ij}$ evolve with slopes $\beta_{ij}$, and a loading matrix $\Lambda\in\mathbb{R}^{p\times q}$ links the levels to the measurements:
\begin{equation}
\begin{aligned}
\nu_{ij}&=\nu_{i,j-1}+\Delta t_{ij}\,\beta_{i,j-1}+\eta_{ij},\\
\beta_{ij}&=\beta_{i,j-1}+\zeta_{ij},\\
x_{ij}&=\Lambda\nu_{ij}+\varepsilon_{ij}.
\end{aligned}
\label{eq:continuous-generator}
\end{equation}
The level and slope equations apply for $j\geq2$. The innovations $\eta_{ij}$ and $\zeta_{ij}$ and the measurement errors $\varepsilon_{ij}$ are independent, zero-mean Gaussian variables with covariance matrices $\Delta t_{ij}\,\mathrm{diag}(\sigma_\nu^2)$, $\Delta t_{ij}\,\mathrm{diag}(\sigma_\beta^2)$ and $\mathrm{diag}(\sigma_\varepsilon^2)$, respectively. The latent levels and slopes take values in a continuous space rather than a finite set of states. 

Once a simulated cohort has been generated, the fixed reference model $\mathcal{M}_0$ is applied and its assignments are converted to the same reference categories as for $\mathcal{D}$. The cohort then undergoes the selection and recovery analysis in Sections~\ref{sec:perturbations} and~\ref{sec:refit-mapping}. %Random subset memberships are shared across simulated cohorts. Model-guided scores are recomputed from each cohort, evaluating the selection procedure under its generating process. When an external selection criterion cannot be reapplied to simulated measurements, the observed subset memberships are retained. This gives a calibration conditional on those selected groups, as for LLM-guided selection in the MS PATHS application (Supplementary Section~S1).

Simulated subsets are obtained either by recomputing the selection or, when a criterion cannot be reapplied to simulated data, by retaining the observed memberships. Retaining individual memberships preserves the exact observation counts and times within each corresponding subset across observed and simulated cohorts. When selection is recomputed, the full cohort's observation schedule is preserved, but the schedules of the selected subsets may differ. Calibration therefore incorporates the observation design under the specified selection protocol; it does not by itself establish that guided gains are independent of differences in follow-up.

This repeated analysis supplies the benchmarks for calibration. For reference category $m$ and strategy $\omega$, let $\tilde F_{\mathrm{obs}}$ denote median F1 across the observed refits. The corresponding benchmark values $\tilde F_{\mathrm{discrete}}$ and $\tilde F_{\mathrm{continuous}}$ are obtained by first taking median F1 within each simulated cohort and then the median across cohorts. The calibrated discreteness index is
\begin{equation}
I_m^\omega=\frac{\tilde F_{\mathrm{obs}}-\tilde F_{\mathrm{continuous}}}
{\tilde F_{\mathrm{discrete}}-\tilde F_{\mathrm{continuous}}}.
\label{eq:discreteness-index}
\end{equation}
All three terms refer to the same reference category and strategy. Because each strategy is calibrated against its own benchmarks, its indices are not directly comparable with those of other strategies. The continuous benchmark anchors the scale at zero and the discrete benchmark at one; values can fall outside this range. The resulting indices complement the random recovery and guided gains by locating recovery relative to the specified generating processes. Together, the stability profile and the calibrated indices form the discreteness profile of each reference category.

Indices are reported only when the ranges of cohort-level median F1 in the discrete and continuous benchmarks do not overlap. Percentile bootstrap 95\% CIs resample the observed refits and the simulated cohorts within each benchmark. Mixed and heterogeneous scenarios are placed on a specified strategy's scale using its unchanged benchmark anchors. Interpretation remains conditional on $\mathcal{D}$, $\mathcal{M}_0$, the fixed reference categories, the selection protocol, the refitting and mapping procedures and the generating models. 

\section{Author contributions}
S.W. and C.S. contributed equally to this work.\\
Conceptualisation: S.W., C.S., H.B., H.W.\\
Methodology: S.W., C.S., M.W., H.B.\\
Software: S.W., C.S., E.v.d.H.\\
Validation: S.W., C.S.\\
Formal analysis: S.W., C.S.\\
Investigation: S.W., C.S., S.F., E.v.d.H., D.A.H.\\
Resources: S.F., E.v.d.H., D.A.H., H.W.\\
Data curation: S.F., E.v.d.H., D.A.H.\\
Visualisation: C.S.\\
Supervision: H.B., H.W.\\
Project administration: S.W., C.S.\\
Funding acquisition: H.B.\\
Writing -- original draft: S.W., C.S.\\
Writing -- review and editing: all authors.

\section{Funding}
This work was supported by the Deutsche Forschungsgemeinschaft (DFG, German Research Foundation) Project-ID 499552394 SFB 1597 Small Data.

\section{Competing interests}
S. Frase has received speaker honoraria from Alexion, Merck, Roche and Novartis, consulting honoraria from Novartis and Neuraxpharm and travel sponsoring from Merck. H. Wiendl receives research support from Deutsche Forschungsgemeinschaft (DFG), Deutsche Myasthenie Gesellschaft e.V., European Union, Alexion, Amicus Therapeutics Inc., Argenx, Biogen, CSL Behring, F. Hoffmann - La Roche, Genzyme, Merck KgaA, Novartis, Roche, UCB Biopharma as well as speaker and/or consultancy fee from Alexion, Argenx, Argobio, AOCN, AstraZeneca, BGP Products Operations GmbH, Biogen, Bristol Myers Squibb, CEMCAT, Dianthus, EMD Serono, EPG Health/Medthority, Fondazione Cariplo, Genzyme, Idorsia, Immunic, Immunovant, INmune Bio\_Syneos Health, Kohlhammer, LTS, Lundbeck, Merck, MS at the Limits, Muna Therapeutics, Myrobalan Therapeutics, Neurodiem, NMSS, Novartis, Ology, PSL Group, Red Nucleus, Roche, Samsung, Sangamo, Sanofi, Springer, StreamedUp, Swiss MS Society, Teladochealth, Toleranzia, Teva, UCB, Uvet, Viatris, WebMD global. He is a member of Scientific Advisory Boards from Alexion, Argenx, Biocryst, Bristol Myers Squibb, Cellerys, Galapagos, Janssen, Merck, Novartis, Sandoz-Hexal, and uniQure biopharma B.V. D. A. Häring is an employee of Novartis Pharma AG. The remaining authors declare no competing interests.

\section{Acknowledgements}
We thank the MS PATHS network, its participating sites and the people with MS who contributed their data.

\section{Data availability}
The MS PATHS data analysed in this study are not publicly available. They contain patient-level clinical and imaging information that is subject to data protection regulations and to the data-use agreements of the MS PATHS network~\cite{mowry_harnessing_2020}. Anonymised data can be obtained for the purpose of replicating the findings of this study on reasonable request to H.W.

\section{Code availability}
All analyses were performed using Python 3.11. 
The dPRO package and the code that reproduces the analyses, figures and reported numbers will be made publicly available upon publication in a peer-reviewed journal.

\end{document}

\maketitle
\thispagestyle{plain}

\section{MS PATHS data and model implementation}
\label{app:ms-paths}

\subsection{Study population and measurements}

We used the MS PATHS data with the factor scores and reference state assignments of Ganjgahi et al.~\cite{supp_mowry_harnessing_2020, supp_ganjgahi_ai-driven_2025}: 2,310 patients with 6,891 routine-care visits on a six-month grid. % TODO (H.W./S.W.): explain the difference to the 2,080 and 2,280 MS PATHS patients reported by Ganjgahi et al., and how relapses were assigned to the six-month grid.
Patients contributed two to nine visits (median three), with a median follow-up of 24 months. We retained the four published factors for physical disability, brain damage, relapse and subclinical disease activity. They summarise seven measurements: walking speed, manual dexterity and processing speed (iPad-based tests adapted from the Timed 25-Foot Walk, the Nine-Hole Peg Test and the Symbol Digit Modalities Test), the relapse indicator, T2 lesion volume, brain parenchymal fraction and the number of new or enlarging T2 lesions. The reference labels assigned 2,724 visits (39.5\%) to Early Mild Evolving MS, 1,085 (15.7\%) to Asymptomatic Activity, 1,179 (17.1\%) to Relapse and 1,903 (27.6\%) to Advanced MS.

\subsection{Reference HMM and refitting procedure}

The eight-state reference HMM~\cite{supp_ganjgahi_ai-driven_2025} used Gaussian emissions with state-specific means and full covariance matrices for the four factor scores:
\[
x_{ij}\mid z_{ij}=k\sim \mathcal{N}(\mu_k,\Sigma_k),\qquad P(\Delta t)=P^{\Delta t/6},
\]
where $P$ is the six-month transition matrix and $\Delta t$ is measured in months. Viterbi-decoded states were grouped into Early Mild Evolving MS (states 1--3), Asymptomatic Activity (state 4), Relapse (states 5--6) and Advanced MS (states 7--8).

\label{app:visit-grid}The data set contained one record per patient and six-month grid point; periods without a visit were left missing. Routine-care visits were assigned to the nearest grid point. Two thirds of consecutive records were 12 to 30 months apart. The binary relapse indicator was recorded at 1,604 records; at least 425 of these were assigned to meta-states other than Relapse. All models used the time between grid points in $P^{\Delta t/6}$, and the simulated cohorts kept these times. The calibration therefore accounts for the visit schedule but not for how visits were assigned to the grid, which may affect how distinct short relapses appear.

Refits used the same Gaussian HMM specification, with factor scores standardised by the training subset's means and standard deviations. Models were initialised by CLARA clustering~\cite{kaufman_finding_1990} and fitted by expectation--maximisation with the published priors on state means, covariances and probabilities. Fitting stopped at an absolute log-likelihood change below 0.01 or after 10,000 iterations. Numerical failures and fits with fewer occupied Viterbi states than requested were restarted from seeded k-means initialisations. Primary refits used eight states; resolution analyses used 4--15 states, mapped to the same four meta-states.

\subsection{Perturbation, mapping and agreement settings}
\label{app:agreement-settings}

Each strategy generated 100 subsets of 1,155 patients. Model-guided selection used ten-fold cross-fitting with new folds in each repetition and eight-state HMMs; held-out trajectories were scaled using the training folds' means and standard deviations. LLM-guided selection is specified in Section~\ref{app:llm-prompts}.

Mapping used Mahalanobis distances between the mean factor profiles of grouped fitted states and reference meta-states, with every reference meta-state represented. Profiles and the covariance matrix were calculated from the selected patients' visits. 
For reference category $m$ and guided strategy $\omega$, the guided gain was
\begin{equation}
\Delta_m^\omega=\operatorname*{median}_{1\leq r,r'\leq R}
\left(\mathrm{F1}_{rm}^{\omega}-\mathrm{F1}_{r'm}^{\mathrm{rand}}\right),\qquad
\omega\in\{\mathrm{model},\mathrm{LLM}\}.
\label{eq:guided-gain}
\end{equation}
This estimator also summarised changes in accuracy; for mapping distances, subtraction was reversed so that positive values indicated smaller distances under guided selection. Percentile bootstrap 95\% CIs used 2,000 resamples, drawing refits independently within each strategy. Intervals for mean reassignment matrices also resampled refits. These intervals describe perturbation and refitting variability conditional on the observed cohort.

\subsection{Simulation generators}

We generated five cohorts for each discrete, continuous and mixed scenario, and three for each heterogeneous scenario ($\chi=0.25$, $0.5$ or $0.75$). All cohorts retained the observed patient and visit counts and visit times.

\paragraph{Discrete generator.} Each patient's initial state was drawn from the reference HMM posterior given their observed trajectory; subsequent states and measurements were drawn from its transition and emission distributions.

\paragraph{Continuous generator.} The local linear trend model in Equation~(1) of the main text used two latent dimensions for the four rank-normalised factor scores. The $4\times2$ loading matrix $\Lambda$ had unit diagonal entries and zeros above the diagonal. We fitted shared parameters by maximum likelihood via the Kalman filter, with a diffuse initial distribution $(\nu_{i1},\beta_{i1})\sim\mathcal{N}(0,10^4\mathbf{I})$. Simulated initial states were drawn from each patient's Kalman-smoothed latent-state distribution at the first visit; scores were transformed back using empirical marginal quantile functions.

\paragraph{Mixed generator.} We fitted the continuous background to visits outside the reference Relapse meta-state. A binary Markov process switched between background and relapse observations, starting from the patient's first reference relapse indicator. Six-month entry and persistence probabilities, estimated from the reference labels, were $\kappa_{01}=0.088$ and $\kappa_{11}=0.42$; longer intervals used powers of this transition matrix. Relapse observations were drawn from HMM states 5 or 6, weighted by their reference-label frequencies, while the continuous background continued to evolve. 

\paragraph{Selection and calibration.} Random subset memberships were shared across simulated cohorts; model-guided scores and subsets were recomputed from the simulated factor scores. LLM-guided subsets retained their observed patient memberships because the generators did not produce the clinical measurements required for new LLM comparisons. LLM-guided calibration was therefore conditional on the observed selections, with identical visit counts and times in corresponding subsets. Mixed and heterogeneous scenarios used the random-selection calibration scale.

\section{LLM-guided selection}
\label{app:llm-prompts}

\subsection{Comparison protocol}

Each comparison presented two trajectories, labelled A and B, using the seven measurements underlying the factor scores and the visit timing specified in the full prompt below. These are the measurements the reference HMM is based on. Values were shown in their original units, rounded to four significant digits, and missing values as \texttt{missing}. Patient identifiers, factor scores and state assignments were excluded.

Each patient was compared with 100 other patients and each pair was presented in both orders, resulting in 231,000 comparisons.

Responses were generated with Gemma-4-31B-it (\texttt{google/gemma-4-31B-it}) in vLLM 0.23.0, locally run on a NVIDIA H100 GPU. Sampling used temperature 1.0, top-$p$ 0.95, top-$k$ 64. All resulting responses were valid.

Reversing presentation order changed the selected patient in 19.3\% of pairs. Consistent pairs contributed one comparison of unit weight; inconsistent pairs contributed opposing comparisons of weight one-half each.

\subsection{Patient scores and subset selection}

A regularised Bradley--Terry model~\cite{supp_bradley_rank_1952} combined the comparisons into preference scores $\psi_i$, using the quadratic penalty $\lambda\sum_{i=1}^{N}\psi_i^2/2$ with $\lambda=1$. Scores were centred to mean zero.

Each repetition sampled a Plackett--Luce ranking~\cite{supp_luce_individual_1959, supp_plackett_analysis_1975} from these fixed scores at ranking temperature $\tau=1$ and retained the first 1,155 patients. Thus, subset variation came from ranking draws, with the LLM judgements held fixed.

\subsection{Full prompt}

Requests used the model's chat template with the following fixed system message:

\begin{lstlisting}[style=prompt]
You are comparing two longitudinal trajectories of people with multiple sclerosis.

Determine which trajectory can be more clearly represented by a small number of clinically coherent states separated by identifiable transitions.

Judge trajectory structure not just disease severity, number of visits, duration of follow-up, or amount of clinical information.

Prefer the trajectory with:

1. Internally coherent periods: visits within the same period have similar multi-marker profiles.
2. Clear separation: consecutive periods differ across multiple clinical domains, rather than through one noisy marker.
3. Temporally meaningful transitions: changes occur in a plausible order and are not dominated by measurement noise.
4. Efficient representation: the trajectory can be summarized by a small number of states without losing important clinical information.

For chronic progression, a new clinical profile should persist across subsequent visits.

Do not prefer a trajectory merely because:

- it contains more visits;
- it has longer follow-up;
- the patient is more severely affected;
- its markers fluctuate more strongly;
- it remains completely stable.

When visit counts differ, assess the coherence and separation of the available periods relative to the amount of information in each trajectory.

The following markers are available to form your judgement:

- Brain parenchymal fraction (BPF): A unitless MRI-derived measure of normalized whole-brain volume calculated as brain parenchymal volume divided by total intracranial volume. For example, 0.85 means that brain tissue occupies approximately 85\% of the intracranial volume. Lower values indicate less preserved brain tissue and greater whole-brain atrophy; higher values indicate more preserved brain volume.
- Total T2 lesion volume (T2LV): The total volume, in millilitres (mL), of brain lesions that appear hyperintense on T2-weighted or FLAIR MRI. Higher values indicate a greater accumulated T2 lesion burden.
- Manual Dexterity Test average time (MDT): An iPad-based upper-limb function test adapted from the Nine-Hole Peg Test. The patient moves nine pegs into holes and then returns them as quickly as possible. The value is the visit-level average completion time for dominant and nondominant hands in seconds. Lower times indicate better hand and arm dexterity; higher times indicate worse dexterity.
- Walking Speed Test average time (WST): An iPad-assisted test adapted from the Timed 25-Foot Walk. The patient walks 25 feet as quickly as possible and may use their usual walking aid. The value is the completion time in seconds. Lower times indicate faster walking and higher times indicate slower walking and worse mobility.
- Processing Speed Test score (PST): An iPad-based cognitive test adapted from the Symbol Digit Modalities Test. A key links nine symbols to the numbers 1-9, and the patient enters the number corresponding to each presented symbol. The score is the number of correct responses completed in two minutes. Higher scores indicate better cognitive processing speed, attention, visual scanning, and working-memory performance; lower scores indicate worse performance.
- Relapse state: Whether a relapse was recorded for this observation. 0 = patient is not relapsing; 1 = patient is relapsing.
- New or enlarging T2 lesion count (NET2): The number of brain lesions on T2-weighted or FLAIR MRI that are new or have enlarged since the previous MRI scan. 0 means no new or enlarging lesions; higher counts indicate new inflammatory activity, which often occurs without clinical symptoms.
- Visit month: the month associated with the observation in the longitudinal trajectory.
- Months elapsed since previous visit: the time between consecutive observations.

Return only the following JSON:
{"choice": "A"}
or
{"choice": "B"}
\end{lstlisting}

The user message listed Patient A followed by Patient B, with visits ordered by encounter date and visit number:

\begin{lstlisting}[style=prompt]
Patient A:
Visit 1 (month <visit month>):
- months elapsed since previous visit: <value>
- Brain parenchymal fraction (BPF): <value>
- Total T2 lesion volume (T2LV): <value>
- Manual Dexterity Test average time (MDT), seconds: <value>
- Walking Speed Test average time (WST), seconds: <value>
- Processing Speed Test score (PST): <value>
- Relapse state: <value>
- New or enlarging T2 lesion count (NET2): <value>

Visit 2 (month <visit month>):
- months elapsed since previous visit: <value>
...

Patient B:
Visit 1 (month <visit month>):
...
\end{lstlisting}

\bibliographystyle{vancouver}
\bibliography{HMM_state_space_paper,HMM_state_space_paper_supp}